\PassOptionsToPackage{sort&compress}{natbib}
\documentclass[final,5p,times,twocolumn]{elsarticle}
\usepackage[T1]{fontenc}
\usepackage{amsmath,amssymb}
\usepackage{graphicx}
\usepackage{booktabs,multirow}
\renewcommand{\arraystretch}{1.03}
\usepackage{xurl}
\usepackage[hidelinks]{hyperref}
\hypersetup{pdfauthor={Gansen Deng, Chengqian Xian, and Lianbing Deng}}
\makeatletter
\let\ps@pprintTitle\ps@plain
\makeatother

\begin{document}
\begin{frontmatter}
\title{SurvGL: Dynamic Distributional Forecasting of Remaining Generation Length in Large Language Models}
\author[lab,institute]{Gansen Deng\fnref{equal}}
\author[hit]{Chengqian Xian\fnref{equal}}
\author[lab,institute]{Lianbing Deng\corref{corresponding}}
\ead{denglb@qinzhi.tech}

\affiliation[lab]{organization={Guangdong-Macau Joint Laboratory for Advanced and Intelligent Computing},
  city={Zhuhai}, postcode={519031}, country={China}}
\affiliation[institute]{organization={Guangdong Renzhi Technology Research Institute Co. Ltd.},
  city={Zhuhai}, postcode={519031}, country={China}}
\affiliation[hit]{organization={School of Science, Harbin Institute of Technology, Shenzhen},
  addressline={HIT Campus, Shenzhen University Town, Nanshan District},
  city={Shenzhen}, postcode={518055}, country={China}}
\fntext[equal]{Gansen Deng and Chengqian Xian contributed equally to this work.}
\cortext[corresponding]{Corresponding author.}

\begin{abstract}
Accurately predicting large language model (LLM) generation length is critical for latency-aware scheduling, memory allocation, and cost-efficient serving. However, LLM generation length is inherently stochastic and difficult to predict. Prompt-based length estimates fail to account for information revealed during generation, while point estimates cannot quantify the uncertainty associated with response length, particularly the risk of substantially longer outputs. We therefore propose SurvGL (Survival-based Generation Length distribution modeling), which uses LLM decoder hidden states to forecast the full distribution of remaining generation length. A lightweight multilayer perceptron (MLP) estimates the discrete-time hazard of end-of-sequence (EOS) emission. The survival likelihood accommodates right-censored observations from truncated or interrupted requests. We also introduce \textit{SurvGL-AR(1)}, which applies a first-order autoregressive update to smooth decoder hidden states across successive decoding steps. Across four LLMs, three datasets, and three decoding settings, \textit{SurvGL} and \textit{SurvGL-AR(1)} achieve lower step-weighted integrated Brier scores (Global-IBS) than both baselines in 31 and 30 of the 36 configurations, respectively. Their prediction heads update 128 forecasts in 0.17--0.40\,ms per batch, with speedups of 4.1--14.8$\times$ over the faster baseline. These results support further implementation of \textit{SurvGL} for uncertainty-aware LLM serving.

\end{abstract}

\end{frontmatter}

\section{Introduction}
Large language models (LLMs) are widely deployed across real-world applications, where the length of generated outputs directly influences inference latency and operational costs~\cite{muller2025optimizing}. An unexpectedly verbose response from a request can induce significant delays and elevate server load if such a situation is not anticipated. Consequently, accurately predicting generation length is essential for efficient request scheduling and resource management in large-scale LLM serving systems~\cite{prompt2length,qiu2024proxy}.

However, predicting generation length remains inherently challenging due to the stochastic nature of LLM generation. LLMs generate outputs autoregressively, so the exact generation length is generally unknown at the time of request arrival~\cite{vaswani2017attention}. Moreover, even for the same prompt, decoding randomness can lead to substantial variations in generation length~\cite{prompt2length,zheng2023response}. As a result, deterministic or point-estimate methods often produce unreliable predictions. This motivates modeling generation length as a random variable, capturing its full distribution rather than relying on a single predicted value.

To address these challenges, we build on \textbf{\textit{SurvGL}} (\textbf{Surv}ival-based \textbf{G}eneration \textbf{L}ength distribution modeling), a framework for forecasting the distribution of remaining generation length. \textit{SurvGL} formulates the LLM generation process as a discrete-time time-to-event problem, where generation terminates upon emitting the end-of-sequence (EOS) token. This formulation enables direct estimation of the survival function of the remaining generation length and naturally supports dynamic prediction during generation.

Our earlier conference paper, accepted for publication at the 4th CAAI International Conference on Artificial Intelligence \mbox{(CICAI 2026)}~\cite{deng2026survgl}, used a fixed concatenation of intermediate decoder layers. This study extends the CICAI conference paper by adding validation-based layer and fusion selection and an AR(1) variant that smooths decoder states across decoding steps. The evaluation increases the generation cap from 512 to 2,048 tokens and assesses completion-probability calibration, prediction-interval coverage, and agreement with empirical length distributions from repeated generations before the first output token.

This paper makes three contributions. (1) We formulate the prediction of remaining generation length during LLM decoding as a discrete-time survival problem. By treating end-of-sequence emission as the event of interest, we update the distribution of remaining length at each decoding step and incorporate requests that reach the generation cap as right-censored observations. (2) We equip the lightweight \textit{SurvGL} hazard predictor with validation-selected decoder layers and fusion operators. Current-state \textit{SurvGL} uses the hidden states at the latest decoding step, while \textit{SurvGL-AR(1)} incorporates temporal information through autoregressive smoothing. Both variants produce a batch of 128 forecasts from decoder hidden states in under $0.5$\,ms. (3) We evaluate both variants across four LLMs, three public datasets, and three decoding settings. Both variants outperform the baseline methods in most experimental configurations, with more pronounced improvements for requests with longer responses.

\section{Related work}\label{Related_Work}

\paragraph{Prompt-based and dynamic length prediction}
Predicting the generation length of LLMs has recently attracted attention due to its impact on request ordering and resource allocation in LLM serving~\cite{jin2023s3,zheng2023response,qiu2024proxy}. Early methods estimate generation length directly from the input prompt using lightweight predictors. Prompt2Length predicts output length by classifying prompts into length buckets~\cite{prompt2length}, while Qiu et al.\ fine-tune a lightweight DistilBERT proxy to predict output length from the input prompt before decoding~\cite{qiu2024proxy}. These forecasts are available before the first output token but do not make use of the additional evidence provided during decoding. To account for this, TRAIL uses intermediate decoder embeddings to predict the remaining length of an active request~\cite{shahout2024dont}. Piotrowski et al.\ combine representations across layers with a graph regressor~\cite{piotrowski2025graph}. OUTLETS reads representations from the draft decoder in a speculative decoding system~\cite{wen2026outlets}.

\paragraph{Distributional forecasts and termination}
Under stochastic decoding, repeated generations from the same prompt can differ substantially in length. To account for this variation, Zheng et al.\ model output length with a heavy-tailed log-$t$ distribution and use its tail probabilities to account for unusually long responses when prioritizing requests~\cite{zheng2026uncertainty}. Chen et al.\ represent output-length uncertainty with prediction intervals and revise the interval estimate as decoding proceeds~\cite{chen2025robust}. SageSched estimates the output-length distribution from the observed lengths of past requests with similar prompts, as measured by cosine similarity between prompt embeddings~\cite{gan2026sagesched}.

\paragraph{Layer selection and fusion}
Probing studies show that linguistic information can be accessible at different depths of a pretrained language model~\cite{tenney2019bert}. For length prediction specifically, TRAIL tests which decoder layers yield useful embeddings~\cite{shahout2024dont}, and Merzouk et al.\ use linear probes to compare individual layers and their concatenation for estimating remaining generation length~\cite{merzouk2026remaining}. Fusion provides another design choice. ELMo learns task-specific scalar mixtures across layers~\cite{peters2018deep}, and Gwak and Jung compare strategies for fusing LLM embeddings in text classification~\cite{gwak2025layer}. 

\section{Methods}\label{Method}
\subsection{Problem formulation}
\label{Problem_Formulation}

In \textit{SurvGL}, we formulate the problem of predicting the remaining number of tokens during decoding as a discrete-time survival analysis task, where generation is viewed as a time-to-event process and the EOS token is treated as the terminal event.

At decoding step $k$, an active request has generated $k$ 
non-EOS tokens and has neither emitted EOS nor reached the 
generation cap $T_{\max}$. Let $T$ denote the underlying generation 
length, defined as the number of tokens generated in the absence of external truncation. Our prediction target is the conditional distribution of the remaining generation 
length $y^{(k)}=T-k$, given the representation $\mathbf{r}^{(k)}$ derived 
from the available hidden states in the decoder blocks of an active request.

In practice, not all requests terminate naturally with EOS. Generation may be interrupted by user intervention, runtime 
failures, or the generation cap $T_{\max}$. Such requests can be treated as right-censored observations, for which the underlying generation lengths are unknown but are bounded below by their observed lengths.

Instead of directly parameterizing the survival function, we model the discrete-time hazard function~\cite{brown1975statistical}. This choice is well suited to neural network training~\cite{kvamme2019time}. The resulting survival function is bounded and nonincreasing by construction, without additional constraints or normalization~\cite{lee2018deephit}.

Specifically, we model the conditional hazard function of 
the remaining generation process as

\begin{equation}
\lambda^{(k)}(t)=\mathbb{P}\!\left(
y^{(k)}=t\mid y^{(k)}\geq t,\mathbf{r}^{(k)}
\right),\;\;t=1,\ldots,L_k - 1,
\label{eq:hazard}
\end{equation}

where $L_k = T_{\max}-k$ is the upper bound on the remaining token count at step $k$. The corresponding survival function is derived as

\begin{equation}
S^{(k)}(t)=\mathbb{P}\!\left(y^{(k)}>t\mid\mathbf r^{(k)}\right) =\prod_{j=1}^{t}\left(1-\lambda^{(k)}(j)\right),
\;\;1\le t \leq L_k - 1.
\label{eq:survival}
\end{equation}

The probability mass function (PMF), denoted by $p^{(k)}(t)=\mathbb{P}({y}^{(k)}=t\mid\mathbf{r}^{(k)})$, is given by

\begin{equation}
p^{(k)}(t)=
\begin{cases}
\displaystyle
\lambda^{(k)}(t)
\prod_{j=1}^{t-1}\left(1-\lambda^{(k)}(j)\right),
& 1\leq t \leq L_k-1, \\[6pt]
\displaystyle
\prod_{j=1}^{L_k-1}\left(1-\lambda^{(k)}(j)\right),
& t=L_k, \\[6pt]
0, & \text{otherwise}.
\end{cases}
\label{eq:pmf}
\end{equation}

\subsection{Predictor architecture}
\label{sec:hazard_head}

Given the representation $\mathbf r^{(k)}$ derived from hidden states, a multilayer perceptron (MLP) projects it to a 512-dimensional hidden space, applies a ReLU activation, and maps the result to hazard logits:

\begin{equation}
\begin{aligned}
\mathbf a^{(k)}
  &= W_2\,\operatorname{ReLU}(W_1\mathbf r^{(k)}+\mathbf b_1)
     +\mathbf b_2,\\
\lambda^{(k)}(t)
  &= \sigma(a_t^{(k)}), \qquad 1\le t<L_k ,
\end{aligned}
\label{eq:hazard-head}
\end{equation}

\begin{figure*}[!t]
\centering
\input{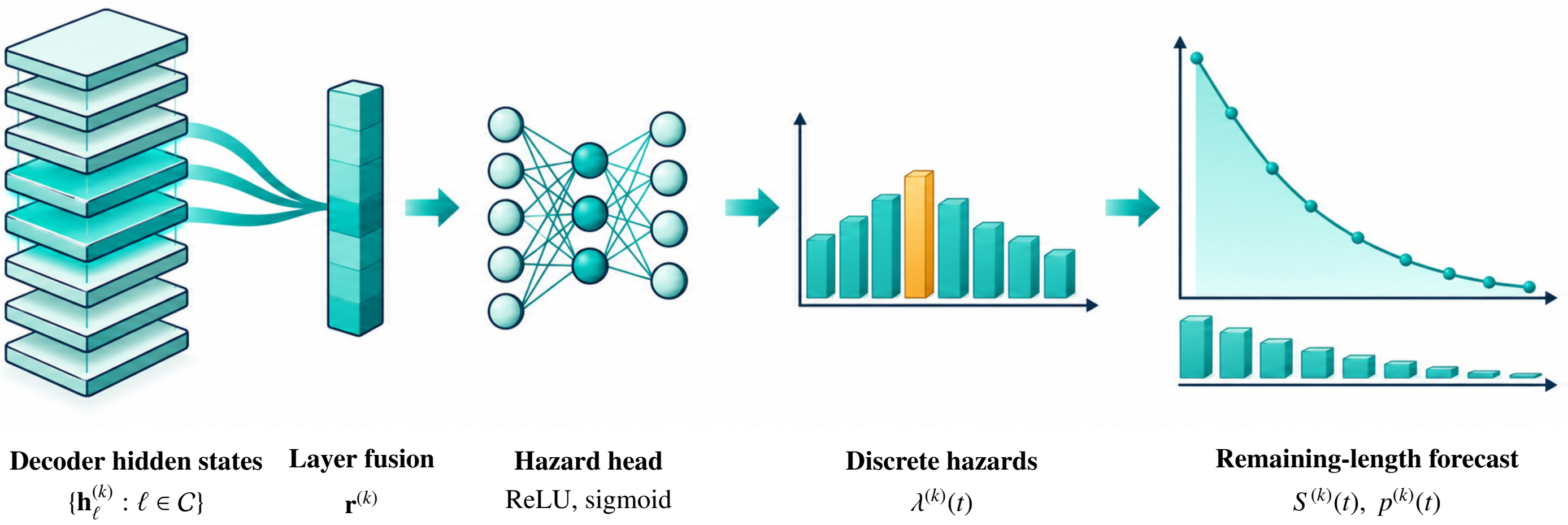}
\caption{The predictor architecture of SurvGL.}
\label{fig:survgl_architecture}
\end{figure*}

Figure~\ref{fig:survgl_architecture} illustrates the architecture of the MLP predictor. The construction of $\mathbf r^{(k)}$ from the available decoder hidden states is described in Sections~\ref{sec:layer_selection} and~\ref{sec:temporal_smoothing}.

\subsection{Training with censored requests}
\label{sec:censored_training}

For each request $i$, we define an event indicator $\delta_i$ as follows.

\begin{equation}
\delta_i =
\begin{cases}
1, & \text{if EOS is observed},\\
0, & \text{if the request is right-censored}.
\end{cases}
\end{equation}

For a right-censored request, let $m_i^{(k)}$ be the number of additional non-EOS tokens observed after step $k$. Its remaining length satisfies $y_i^{(k)}>m_i^{(k)}$. The likelihood contribution of request $i$ at step $k$ is

\begin{equation}
\mathcal{L}_i^{(k)}
=
\begin{cases}
p_i^{(k)}\!\left(\min\{y_i^{(k)},L_k\}\right), & \delta_i=1,\\
S_i^{(k)}\!\left(m_i^{(k)}\right), & \delta_i=0.
\end{cases}
\end{equation}

At the cap, $m_i^{(k)}=L_k-1$, so the censored likelihood is the probability mass in the terminal bin. We minimize the negative log-likelihood
\begin{equation}
\mathcal L=-\sum_i\sum_k\log\mathcal L_i^{(k)}.
\end{equation}

\subsection{Evaluation metrics}
\label{sec:evaluation_metrics}

A reliable distributional predictor should not only produce accurate predictions of the remaining generation length but also provide well-calibrated probabilities and uncertainty estimates that can support downstream decision-making. We assess these properties with the integrated Brier score (IBS), expected calibration error (ECE), and prediction-interval coverage. We also use Kullback--Leibler (KL) divergence to assess agreement between the empirical distribution and the predicted distribution.

\paragraph{Distributional accuracy}
We adopt the Brier score~\cite{brier1950verification} to measure 
the accuracy of predicted survival probabilities at individual 
future time points. Specifically, at generation step $k$ where there is at least one eligible request, the 
Brier score at a future horizon $t$ is defined as

\begin{equation}
    BS_k(t) =
    \frac{1}{n_k} \sum_{i=1}^{n_k}
    \left(
        \mathbb{I}(y_i^{(k)} > t)
        - \hat{S}_i^{(k)}(t)
    \right)^2,
    \quad t=1,\ldots,L_k - 1,
\end{equation}

where $n_k$ is the number of eligible requests at step $k$ and
$\hat{S}_i^{(k)}(t)$ is the predicted probability that request $i$
requires more than $t$ additional tokens. As a strictly proper scoring rule for 
binary probabilistic predictions, the Brier score rewards 
accurate probability estimates, with lower values indicating 
better predictive performance.

To assess the overall accuracy of the predicted survival 
distribution rather than its accuracy at a particular time 
point, we average the Brier scores across the evaluated thresholds to obtain the IBS~\cite{graf1999assessment}.

\begin{equation}
    IBS_k = \frac{1}{L_k - 1}
    \sum_{t=1}^{L_k - 1} BS_k(t),\; k = 0, \ldots, T_{max} - 2
\end{equation}

Since the number of valid samples varies across generation steps, we further aggregate the IBS values into a global metric weighted by the corresponding sample sizes and define $\mathrm{Global\text{-}IBS}$ as

\begin{equation}
    \mathrm{Global\text{-}IBS} =
    \frac{
        \sum_{k=0}^{T_{\max}-2} n_k \, IBS_k
    }{
        \sum_{k=0}^{T_{\max}-2} n_k
    }.
\end{equation}

Global-IBS provides a unified measure of distributional prediction 
accuracy throughout the generation process and can be used for evaluating the performance of each predictor.

\paragraph{Completion-probability calibration}
Beyond overall distributional accuracy, it is important to 
assess whether the predicted probability of completing 
generation within a given token budget agrees with the 
corresponding empirical completion frequency. This property is 
particularly relevant to downstream scheduling decisions that 
rely on the estimated probability of request completion within 
a specified token budget.

Let $\mathcal E$ denote the eligible request--step pairs $(i,k)$ with observed EOS.
For a budget of $b$ additional non-EOS tokens, let $\mathcal E_b=\{(i,k)\in\mathcal E: b < L_k\}$.
The predicted completion probability and observed outcome are

\begin{equation}
    q_{i,k,b} = 1-\hat{S}_i^{(k)}(b),
    \qquad
    o_{i,k,b} = \mathbb{I}(y_i^{(k)}\le b).
\end{equation}

We partition 
the predicted completion probabilities into ten equal-width 
intervals $I_r=[(r-1)/10,r/10)$, $r=1,\ldots,10$, with 
the right endpoint included in $I_{10}$. The corresponding 
bins are defined as

\begin{equation}
    B_{r,b} =
    \{(i,k)\in\mathcal E_b:q_{i,k,b}\in I_r\}.
\end{equation}

For each nonempty bin $B_{r,b}$, we compute its mean 
predicted completion probability and empirical completion 
frequency, respectively, as

\begin{equation}
    \bar q_{r,b} =
    \frac{1}{|B_{r,b}|}
    \sum_{(i,k)\in B_{r,b}} q_{i,k,b},
    \qquad
    \bar o_{r,b} =
    \frac{1}{|B_{r,b}|}
    \sum_{(i,k)\in B_{r,b}} o_{i,k,b}.
\end{equation}

The absolute difference between these two quantities measures 
the calibration error within the bin. By aggregating these 
errors across nonempty bins, weighted by their relative sample 
sizes, we obtain the expected calibration error at token budget $b$.

\begin{equation}
    \mathrm{ECE}_{10}(b)=
    \sum_{\substack{r=1\\|B_{r,b}|>0}}^{10}
    \frac{|B_{r,b}|}{|\mathcal E_b|}
    \left|\bar q_{r,b}-\bar o_{r,b}\right|.
    \label{eq:calibration_error}
\end{equation}

\paragraph{Prediction-interval coverage}
While completion-probability calibration evaluates the reliability 
of probability estimates at individual token budgets, 
prediction-interval coverage examines whether the predicted 
distribution provides well-calibrated uncertainty ranges for 
the remaining generation length.

Let $Q_{i,k}(u)$ denote the smallest remaining token count at 
which the predicted cumulative probability reaches or exceeds 
$u$. The empirical coverage of the central 90\% prediction interval is

\begin{equation}
    \mathrm{Cov}_{90}
    =
    \frac{1}{|\mathcal E|}
    \sum_{(i,k)\in\mathcal E}
    \mathbb{I}\!\left\{
        Q_{i,k}(0.05)
        \le y_i^{(k)}
        \le Q_{i,k}(0.95)
    \right\}.
    \label{eq:interval_coverage}
\end{equation}

The nominal coverage is 0.90. Coverage below this level 
indicates that the prediction intervals fail to capture the 
true remaining generation lengths as frequently as intended, 
whereas coverage above this level may indicate overly 
conservative uncertainty estimates. 

\paragraph{Agreement with repeated generations at step zero}
For a fixed prompt, let $\pi_{\rm emp}(t)$ denote the observed fraction of repeated generations in bin $t$ and $\pi(t)=p^{(0)}(t)$ the predicted mass, for
$t=1,\ldots,L_0$. We assess the agreement between them using KL divergence:
\begin{equation}
    \begin{aligned}
    D_{\mathrm{KL}}(\pi_{\rm emp}\Vert\pi)
      &=\sum_{t:\pi_{\rm emp}(t)>0}
      \pi_{\rm emp}(t)
      \log\frac{\pi_{\rm emp}(t)}{\pi(t)} .
    \end{aligned}
    \label{eq:initial_kl}
\end{equation}

\subsection{Decoder-layer selection and fusion}
\label{sec:layer_selection}

Hidden states from different decoder layers may capture 
different aspects of the generation process and thus vary 
in their predictive utility for remaining generation length. 
Although combining multiple layers may provide complementary 
information, it may also introduce redundant features and 
increase computational overhead. We therefore adopt a 
two-stage selection procedure that first constructs candidate 
layer sets based on predictive performance and representational 
properties, and then determines the final layer configuration 
and fusion operator based on validation performance.

\paragraph{Anchor-layer selection}
Let $\mathcal C$ denote a pool of candidate decoder layers 
and let $\mathbf h_\ell^{(k)}$ denote the available hidden 
state from layer $\ell$ at decoding step $k$. For each current-state
prediction method $g$, we first train a separate predictor 
using the hidden state of each candidate layer as its sole 
input. The layer yielding the lowest validation Global-IBS 
is selected as the anchor layer:

\begin{equation}
    \ell_{g,1}
    =
    \arg\min_{\ell\in\mathcal C}
    \operatorname{Global\text{-}IBS}_{\mathrm{val}}
    (g,\ell).
    \label{eq:anchor_layer}
\end{equation}

The anchor layer serves both as the starting point for 
subsequent layer selection and as the single-layer baseline 
against which multi-layer configurations are evaluated.

\paragraph{Representation analysis}
To identify additional layers that may provide complementary 
information to the anchor layer, we characterize each 
candidate layer in terms of its effective dimension and 
its representational similarity to other layers.

Let $\mathcal I$ be a set of $N$ request--step pairs sampled 
from the training partition, where each pair $(i,k)\in\mathcal I$ 
identifies request $i$ at decoding step $k$. For each candidate 
layer $\ell$, we construct a hidden-state matrix 
$X_\ell\in\mathbb R^{N\times d_\ell}$ by stacking the 
corresponding hidden-state vectors 
$(\mathbf h_{\ell,i}^{(k)})^\top$ as rows, where $d_\ell$ 
is the hidden-state dimension. The same request--step pairs 
and row ordering are used for all layers to ensure that 
their representations are directly comparable.

To characterize the effective dimension of each layer's 
representation, we compute RankMe from the singular values 
$\sigma_{\ell j}$ of the uncentered matrix 
$X_\ell$~\cite{garrido2023rankme,roy2007effective}:

\begin{equation}
    \operatorname{RankMe}(X_\ell)
    =
    \exp\!\left(
        -\sum_j \tilde\sigma_{\ell j}
        \log\tilde\sigma_{\ell j}
    \right),
    \qquad
    \tilde\sigma_{\ell j}
    =
    \frac{\sigma_{\ell j}}
         {\sum_q \sigma_{\ell q}}.
    \label{eq:rankme}
\end{equation}

A higher RankMe score indicates that the representation spans 
a larger number of effective dimensions, suggesting 
potentially richer feature representations.

To quantify representational similarity between layers, 
we employ linear centered kernel alignment 
(CKA)~\cite{kornblith2019similarity}. Specifically, let

\begin{equation}
    H=I_N-\frac{1}{N}\mathbf 1\mathbf 1^\top,
    \qquad
    K_\ell=H X_\ell X_\ell^\top H,
\end{equation}

where $I_N$ is the $N\times N$ identity matrix and 
$\mathbf 1$ is the $N$-dimensional vector of ones. 
The linear CKA between layers $\ell$ and $s$ is defined as

\begin{equation}
    \operatorname{CKA}(X_\ell,X_s)
    =
    \frac{\operatorname{tr}(K_\ell K_s)}
         {\lVert K_\ell\rVert_F
          \lVert K_s\rVert_F},
    \label{eq:cka}
\end{equation}

where $\lVert\cdot\rVert_F$ denotes the Frobenius norm. 
A higher CKA score indicates greater similarity in the 
representational structures of the two layers over the 
same request--step pairs.

Together, RankMe and CKA provide complementary criteria 
for identifying candidate layers with high effective 
dimension and low representational redundancy.

\paragraph{Greedy construction of candidate layer sets}
Starting from the anchor layer, we greedily construct 
an ordered sequence of candidate layers by favoring 
layers with high effective dimension and low 
representational similarity to the already selected layers.

Specifically, we initialize the candidate layer set as 
$A_{g,1}=\{\ell_{g,1}\}$. Given a candidate set 
$A_{g,m}$ containing $m$ layers, we select the next 
layer according to

\begin{equation}
    \ell_{g,m+1}
    =
    \arg\max_{\ell\in\mathcal C\setminus A_{g,m}}
    \frac{
        \operatorname{RankMe}(X_\ell)/
        \max_{s\in\mathcal C}\operatorname{RankMe}(X_s)
    }{
        \max\!\left\{
            \varepsilon,
            \max_{s\in A_{g,m}}
            \operatorname{CKA}(X_\ell,X_s)
        \right\}
    },
    \label{eq:layer-gain}
\end{equation}

where $\varepsilon=10^{-12}$ is set for numerical stability. 
The numerator favors layers with higher effective 
dimension, whereas the denominator penalizes layers 
that are highly similar to any previously selected layer.

After each selection, we construct a new candidate 
layer set as

\begin{equation}
    A_{g,m+1}
    =
    A_{g,m}\cup\{\ell_{g,m+1}\}.
\end{equation}

To limit the computational overhead and the size of the 
configuration search space, we consider fusing at most three 
layers.

\paragraph{Candidate fusion operators}
For the single-layer configuration $A_{g,1}$, the input 
representation $\mathbf r^{(k)}$ is simply the hidden 
state of the anchor layer. For each multi-layer 
configuration $A_{g,m}$, where $m\in\{2,3\}$, we consider 
four alternative fusion operators to combine the 
selected hidden states.

Let $\mathbf x_j$ denote the $D$-dimensional hidden state 
of the $j$-th selected layer after normalization without 
affine parameters. Suppressing the decoding-step index, 
the four fusion operators are defined as

\begin{equation}
\begin{aligned}
    \mathbf r_{\rm add}
    &= \textstyle\sum_{j=1}^{m}\mathbf x_j,\\
    \mathbf r_{\rm mix}
    &= \gamma\textstyle\sum_{j=1}^{m}a_j\mathbf x_j,\\
    \mathbf r_{\rm gate}
    &= \textstyle\sum_{j=1}^{m}b_j\mathbf x_j,\\
    \mathbf r_{\rm cat}
    &= \operatorname{Dropout}
       ([P_1(\mathbf x_1);\ldots;P_m(\mathbf x_m)]).
\end{aligned}
\label{eq:fusions}
\end{equation}

Addition~\cite{gwak2025layer} combines the selected layers 
with equal weights. Scalar mixing~\cite{peters2018deep} 
learns a global scaling factor $\gamma$ and layer-specific 
weights $a_j=\exp(u_j)/\sum_s\exp(u_s)$, where the $u_j$ are 
trainable scalars. Unlike scalar mixing, which uses fixed 
learned weights across inputs, gating computes 
input-dependent weights 
$b_j=\exp(f(\mathbf x_j))/\sum_s\exp(f(\mathbf x_s))$. 
The shared scoring function $f$ consists of a hidden layer 
with 128 units, a hyperbolic tangent activation, and a 
scalar output. Concatenation~\cite{gwak2025layer} projects 
each selected hidden state to 512 dimensions through $P_j$, 
concatenates the projected vectors, and applies dropout 
at a rate of 0.2.

These operators provide different mechanisms for 
combining information across layers, ranging from fixed 
aggregation to learned global weighting, input-dependent 
weighting, and explicit feature concatenation.

\paragraph{Validation-based configuration selection}
The final layer configuration is determined by predictive 
performance rather than representational properties alone. 
For each prediction method $g$, we evaluate the single-layer 
anchor configuration and all combinations of the two 
multi-layer candidate sets and the four fusion operators, 
resulting in nine candidate configurations.

Let $\mathcal F_m$ denote the set of applicable fusion 
operators for a candidate layer set of size $m$:

\begin{equation}
    \mathcal F_m =
    \begin{cases}
        \{\mathrm{id}\}, & m=1,\\
        \{\mathrm{add},\mathrm{mix},
          \mathrm{gate},\mathrm{cat}\}, & m\in\{2,3\},
    \end{cases}
\end{equation}

where $\mathrm{id}$ denotes the identity operator that 
directly uses the anchor-layer hidden state without fusion.

For each candidate configuration $(A_{g,m},F)$, we train 
the corresponding predictor and evaluate its Global-IBS 
on the same validation partition. The optimal number 
of layers and fusion operator are jointly selected as

\begin{equation}
    (m_g^*,F_g^*)
    =
    \arg\min_{\substack{
        m\in\{1,2,3\}\\
        F\in\mathcal F_m
    }}
    \operatorname{Global\text{-}IBS}_{\mathrm{val}}
    (g,A_{g,m},F).
    \label{eq:optimal_layer_configuration}
\end{equation}

If $m_g^*=1$, the predictor retains the anchor layer 
without fusion. Otherwise, the hidden states of the 
$m_g^*$ selected layers in $A_{g,m_g^*}$ are combined 
using the selected fusion operator $F_g^*$.

The resulting representation $\mathbf r^{(k)}$ is then 
supplied to the hazard head. By including the single-layer 
configuration in the search space, this procedure 
determines whether layer fusion is beneficial and, if so, 
how many layers to fuse and which fusion operator to use. 
The final configuration is thus selected based on its 
predictive performance, while the representation-based 
greedy selection limits the configuration search space.

\subsection{Temporal smoothing of selected states}
\label{sec:temporal_smoothing}

Successive decoding steps share the same prompt and largely 
overlapping generated token sequences. Although the current 
hidden state encodes the preceding context, predictive 
information about the remaining generation length may 
persist across steps without being consistently represented 
in individual states. Incorporating historical states may 
therefore help retain persistent predictive information 
while mitigating transient token-level fluctuations.

Motivated by this, we introduce SurvGL-AR(1), which employs 
first-order autoregressive smoothing to aggregate historical 
hidden states. Let $\mathbf v^{(k)}$ denote the stacked 
hidden states of the selected decoder layers at step $k$. 
The smoothed state is recursively defined as

\begin{equation}
\begin{aligned}
    \mathbf z^{(0)} &= \mathbf v^{(0)},\\
    \mathbf z^{(k)} &= \rho\mathbf z^{(k-1)}
                      +(1-\rho)\mathbf v^{(k)},
                      \qquad k\ge 1,
\end{aligned}
\label{eq:ar1}
\end{equation}

where $0\le\rho<1$ controls the trade-off between retaining 
historical information and responding to newly available 
information.

The layer-wise components of $\mathbf z^{(k)}$ are then 
passed through the representation construction described 
in Section~\ref{sec:layer_selection} to produce 
$\mathbf r^{(k)}$, which is subsequently mapped to hazards 
using the same hazard-head architecture as SurvGL.

\section{Experimental setup}
\label{Evaluation}

\subsection{LLMs and decoding settings}
\label{sec:experiment_llms}

{\setlength{\rightskip}{0pt plus 2em}
We use four instruction-tuned LLMs as serving models. These are Qwen2.5-7B-Instruct, Qwen2.5-72B-Instruct~\cite{qwen2.5}, Meta-Llama-3-8B-Instruct, and Meta-Llama-3-70B-Instruct~\cite{llama3modelcard}. 
\par}

For each model, we use greedy decoding (no randomness, temperature $0$, top-$p=1$) and two nucleus sampling settings (medium and high randomness, temperatures $0.4$ and $0.7$, respectively, both with top-$p=0.9$). 

We implement the predictors in PyTorch and run the experiments on a server with eight NVIDIA H20 GPUs (96 GB per GPU), 96 CPU cores, and 512 GB of system memory.

\subsection{Data preparation}
\label{sec:experiment_data}

To ensure a comprehensive evaluation across diverse prompt types and generation length distributions, we conduct experiments on three public datasets: ShareGPT52K~\cite{ryoko2023sharegpt52k}, LMSYS-Chat-1M~\cite{zheng2023lmsyschat1m}, and Alpaca~\cite{alpaca}.

For each dataset, we randomly sample 1,000 prompts for the 7B and 8B models and 300 for the 70B and 72B models. We allocate 50\%, 30\%, and 20\% of the prompts to training, validation, and testing. The generation cap $T_{\max}$ is set to 2,048.

\subsection{Baseline predictors}
\label{sec:experiment_baselines}
We compare \textit{SurvGL} with two baselines adapted to use decoder hidden states. The first uses a log-$t$ distribution with tail-aware estimation (Log-$t$)~\cite{zheng2026uncertainty}. The second uses interval-based prediction (IBP)~\cite{chen2025robust} and estimates survival probabilities under a uniform distribution assumption.

\subsection{Optimization and model selection}
\label{sec:experiment_fitting}

All predictors are trained using AdamW with a learning rate 
of $10^{-3}$, a weight decay of $10^{-5}$, and a batch size 
of 128. Early stopping is performed based on validation 
Global-IBS with a patience of 20 epochs.

Decoder-layer selection and fusion are performed using 
the training and validation partitions of the Alpaca 
dataset under the medium-randomness decoding setting. 

For SurvGL-AR(1), we retain the layer configuration and fusion operator selected for its current-state counterpart. For each LLM, dataset, and decoding setting, we train a separate predictor for each candidate coefficient $\rho\in\{0.1,0.3,0.5,0.7,0.9\}$. We select $\rho$ on the corresponding validation partition and evaluate the selected predictor on the test partition using Global-IBS.

\subsection{Evaluation protocol}
\label{sec:experiment_evaluation}
\label{sec:experimental_grid}
\label{sec:repeated_protocol}

\paragraph{Held-out forecasting}
We evaluate the four fitted predictors on the same testing prompts within each of the 36 configurations. We report Global-IBS for each configuration and the arithmetic mean of the 36 scores. For each Global-IBS score, we obtain 95\% percentile intervals from 2,000 bootstrap resamples of whole test requests.

\paragraph{Error by length and forecast calibration}
For requests with observed EOS, we pool eligible steps across LLMs
and datasets within each decoding setting. We group forecasts by the realized remaining token count to examine how error changes as termination approaches. For the boxplots, we average the step-level scores along each completed response and group responses by their final token counts. Within each configuration, we compute $\mathrm{ECE}_{10}(b)$
from Eq.~\eqref{eq:calibration_error} at $b\in\{16,64,256,1024\}$
and report their mean. We compute
central 90\% interval coverage using Eq.~\eqref{eq:interval_coverage}
over all eligible EOS-observed steps. 

\paragraph{Repeated generation from a fixed prompt}
For each of the 24 configurations with stochastic decoding, we select the held-out prompt with the lexicographically smallest canonical hash and generate 100 responses to that prompt. We compare the empirical length distribution with the forecasts from SurvGL, Log-$t$, and IBP.

\paragraph{Prediction overhead}
For each LLM, we benchmark the trained predictors on stored
validation hidden states at a batch size of 128. We measure the
incremental cost of smoothing by running the SurvGL head with an AR(1)
update at $\rho=0.9$. We report mean latency and 95\% confidence
intervals over 100 timed iterations following 20 warm-up iterations,
along with peak attributed GPU memory and parameter counts.

\section{Results}

\subsection{Layer selection and overall forecast accuracy}

\paragraph{Selected representations}
Table~\ref{tab:selection} shows that the preferred decoder representation varies across both LLMs and predictors. \textit{SurvGL} selects two layers for Qwen2.5-7B and Llama-3-70B, but only a single layer for Qwen2.5-72B and Llama-3-8B. Even when predictors share the same anchor layer, their preferred layer combinations and fusion operators can differ. For example, on Qwen2.5-72B, all three predictors select layer 64 as the anchor layer, but only \textit{SurvGL} retains it without incorporating additional layers. These results indicate that adding layers does not necessarily improve validation performance and that representation selection should account for the characteristics of both the LLM and the predictor.

\begin{table*}[!t]
\centering
\caption{Selected layers and fusion operators by predictor and LLM. Validation Global-IBS is reported as mean $\pm$ standard error. Layer indices are zero-based decoder-block indices and exclude the token-embedding output.}
\label{tab:selection}
\resizebox{\textwidth}{!}{
\begin{tabular}{lllllr}
\toprule
Predictor & LLM & Candidate order & Chosen input & Fusion & Global-IBS \\
\midrule
\multirow{4}{*}{\textit{SurvGL}} & Qwen2.5-7B & L22, L26, L25 & L22+L26 & concatenation & $0.09654\pm0.00351$ \\
 & Qwen2.5-72B & L64, L72, L71 & L64 & identity & $0.05607\pm0.00122$ \\
 & Llama-3-8B & L19, L31, L20 & L19 & identity & $0.03582\pm0.00012$ \\
 & Llama-3-70B & L35, L79, L74 & L35+L79 & gated fusion & $0.03663\pm0.00187$ \\
\midrule
\multirow{4}{*}{\textit{Log-$t$}} & Qwen2.5-7B & L22, L26, L25 & L22+L26 & concatenation & $0.12769\pm0.00063$ \\
 & Qwen2.5-72B & L64, L72, L71 & L64+L72 & scalar mixing & $0.07626\pm0.00045$ \\
 & Llama-3-8B & L19, L31, L20 & L19 & identity & $0.03756\pm0.00059$ \\
 & Llama-3-70B & L35, L79, L74 & L35 & identity & $0.04029\pm0.00044$ \\
\midrule
\multirow{4}{*}{\textit{IBP}} & Qwen2.5-7B & L22, L26, L25 & L22+L26 & gated fusion & $0.12468\pm0.00038$ \\
 & Qwen2.5-72B & L64, L72, L71 & L64+L72 & concatenation & $0.06700\pm0.00053$ \\
 & Llama-3-8B & L20, L31, L19 & L20+L31+L19 & gated fusion & $0.04852\pm0.00026$ \\
 & Llama-3-70B & L35, L79, L74 & L35 & identity & $0.04096\pm0.00013$ \\
\bottomrule
\end{tabular}}
\end{table*}

\paragraph{Held-out forecast accuracy}
As shown in Table~\ref{tab:main_results_decoding}, \textit{SurvGL} and \textit{SurvGL-AR(1)} achieve lower Global-IBS point estimates than both baselines in 31 and 30 of the 36 evaluated configurations, respectively. Mean Global-IBS across the 36 configurations is 0.07290 for SurvGL, 0.07387 for SurvGL-AR(1), 0.08827 for Log-$t$, and 0.09232 for IBP. In particular, \textit{SurvGL} achieves lower Global-IBS than both baselines in all 27 configurations across the two Qwen models and Llama-3-8B, although its advantage is less consistent on Llama-3-70B. These results indicate that \textit{SurvGL} generally provides more accurate distributional forecasts across different LLMs, datasets, and decoding settings, while the extent of its advantage depends on the underlying LLM.

\paragraph{Effect of temporal smoothing}
Temporal smoothing reduces Global-IBS more frequently under stochastic decoding than under greedy decoding (Table~\ref{tab:main_results_decoding}), suggesting that historical hidden-state information may be more beneficial under stochastic decoding.

\begin{table*}[!tbp]
\centering
\caption{Global-IBS across LLMs, datasets, and decoding settings. Each value is followed by its 95\% whole-request bootstrap confidence interval. Bold marks the lowest point estimate among the four methods.}
\label{tab:main_results_decoding}
\resizebox{\textwidth}{!}{
\begin{tabular}{lllrrrr}
\toprule
Decoding & Dataset & LLM & SurvGL & SurvGL-AR(1) & Log-$t$ & IBP \\
\midrule
\multirow{12}{*}{Greedy} & \multirow{4}{*}{ShareGPT52K} & Qwen2.5-7B & $\mathbf{.1159\,[.0909,.1401]}$ & $.1215\,[.0939,.1495]$ & $.1660\,[.1214,.2074]$ & $.1857\,[.1492,.2229]$ \\
 &  & Qwen2.5-72B & $.1035\,[.0724,.1414]$ & $\mathbf{.1014\,[.0678,.1396]}$ & $.1434\,[.0924,.2054]$ & $.1330\,[.0932,.1850]$ \\
 &  & Llama-3-8B & $\mathbf{.0716\,[.0498,.1022]}$ & $.0728\,[.0495,.1052]$ & $.0772\,[.0525,.1110]$ & $.0911\,[.0679,.1238]$ \\
 &  & Llama-3-70B & $.0563\,[.0478,.0668]$ & $.0571\,[.0477,.0678]$ & $\mathbf{.0518\,[.0380,.0674]}$ & $.0606\,[.0507,.0716]$ \\
\cmidrule(l){2-7}
 & \multirow{4}{*}{LMSYS-Chat-1M} & Qwen2.5-7B & $.1199\,[.0785,.1682]$ & $\mathbf{.1176\,[.0853,.1529]}$ & $.1330\,[.0791,.1944]$ & $.1534\,[.1085,.1989]$ \\
 &  & Qwen2.5-72B & $.0867\,[.0634,.1143]$ & $\mathbf{.0864\,[.0632,.1117]}$ & $.1073\,[.0732,.1377]$ & $.0997\,[.0720,.1262]$ \\
 &  & Llama-3-8B & $\mathbf{.0552\,[.0390,.0772]}$ & $.0567\,[.0371,.0843]$ & $.0685\,[.0400,.1156]$ & $.0780\,[.0496,.1218]$ \\
 &  & Llama-3-70B & $.0512\,[.0409,.0632]$ & $.0546\,[.0433,.0685]$ & $\mathbf{.0396\,[.0241,.0559]}$ & $.0496\,[.0401,.0605]$ \\
\cmidrule(l){2-7}
 & \multirow{4}{*}{Alpaca} & Qwen2.5-7B & $\mathbf{.0657\,[.0469,.0911]}$ & $.0775\,[.0488,.1151]$ & $.0928\,[.0522,.1427]$ & $.0875\,[.0634,.1188]$ \\
 &  & Qwen2.5-72B & $\mathbf{.0701\,[.0534,.0869]}$ & $.0791\,[.0563,.1026]$ & $.0932\,[.0661,.1190]$ & $.0943\,[.0725,.1142]$ \\
 &  & Llama-3-8B & $\mathbf{.0891\,[.0373,.1558]}$ & $.0908\,[.0375,.1594]$ & $.0993\,[.0423,.1662]$ & $.0984\,[.0478,.1576]$ \\
 &  & Llama-3-70B & $\mathbf{.0514\,[.0403,.0634]}$ & $.0521\,[.0405,.0640]$ & $.0563\,[.0423,.0693]$ & $.0547\,[.0449,.0652]$ \\
\midrule
\multirow{12}{*}{Medium} & \multirow{4}{*}{ShareGPT52K} & Qwen2.5-7B & $\mathbf{.1011\,[.0825,.1195]}$ & $.1086\,[.0823,.1361]$ & $.1328\,[.0948,.1686]$ & $.1445\,[.1136,.1751]$ \\
 &  & Qwen2.5-72B & $\mathbf{.1078\,[.0715,.1489]}$ & $.1080\,[.0695,.1478]$ & $.1455\,[.0883,.2096]$ & $.1368\,[.0898,.1911]$ \\
 &  & Llama-3-8B & $\mathbf{.0786\,[.0579,.1016]}$ & $.0830\,[.0596,.1098]$ & $.0826\,[.0569,.1130]$ & $.1005\,[.0738,.1311]$ \\
 &  & Llama-3-70B & $.0550\,[.0481,.0635]$ & $\mathbf{.0465\,[.0384,.0567]}$ & $.0483\,[.0367,.0617]$ & $.0588\,[.0486,.0715]$ \\
\cmidrule(l){2-7}
 & \multirow{4}{*}{LMSYS-Chat-1M} & Qwen2.5-7B & $.0861\,[.0676,.1061]$ & $\mathbf{.0835\,[.0635,.1051]}$ & $.1404\,[.0920,.1947]$ & $.1395\,[.0988,.1802]$ \\
 &  & Qwen2.5-72B & $\mathbf{.0777\,[.0564,.1084]}$ & $.0801\,[.0560,.1152]$ & $.1043\,[.0753,.1306]$ & $.0879\,[.0667,.1107]$ \\
 &  & Llama-3-8B & $.0555\,[.0358,.0896]$ & $\mathbf{.0553\,[.0346,.0906]}$ & $.0622\,[.0358,.1072]$ & $.0707\,[.0453,.1151]$ \\
 &  & Llama-3-70B & $.0430\,[.0344,.0519]$ & $.0416\,[.0333,.0507]$ & $\mathbf{.0392\,[.0263,.0526]}$ & $.0464\,[.0369,.0571]$ \\
\cmidrule(l){2-7}
 & \multirow{4}{*}{Alpaca} & Qwen2.5-7B & $\mathbf{.0811\,[.0531,.1117]}$ & $.0885\,[.0525,.1331]$ & $.1152\,[.0624,.1762]$ & $.1108\,[.0664,.1586]$ \\
 &  & Qwen2.5-72B & $\mathbf{.0623\,[.0477,.0842]}$ & $.0666\,[.0529,.0878]$ & $.0872\,[.0597,.1228]$ & $.0844\,[.0654,.1133]$ \\
 &  & Llama-3-8B & $.0495\,[.0351,.0672]$ & $\mathbf{.0492\,[.0343,.0672]}$ & $.0501\,[.0360,.0677]$ & $.0599\,[.0459,.0789]$ \\
 &  & Llama-3-70B & $.0455\,[.0328,.0605]$ & $\mathbf{.0428\,[.0307,.0576]}$ & $.0523\,[.0374,.0684]$ & $.0484\,[.0369,.0616]$ \\
\midrule
\multirow{12}{*}{High} & \multirow{4}{*}{ShareGPT52K} & Qwen2.5-7B & $.1031\,[.0809,.1268]$ & $\mathbf{.1005\,[.0777,.1245]}$ & $.1258\,[.0862,.1672]$ & $.1502\,[.1125,.1926]$ \\
 &  & Qwen2.5-72B & $.0975\,[.0650,.1339]$ & $\mathbf{.0965\,[.0632,.1328]}$ & $.1187\,[.0757,.1700]$ & $.1193\,[.0826,.1646]$ \\
 &  & Llama-3-8B & $\mathbf{.0769\,[.0511,.1091]}$ & $.0775\,[.0486,.1126]$ & $.0796\,[.0507,.1146]$ & $.0999\,[.0660,.1397]$ \\
 &  & Llama-3-70B & $.0582\,[.0471,.0758]$ & $.0632\,[.0494,.0818]$ & $\mathbf{.0560\,[.0389,.0776]}$ & $.0671\,[.0529,.0883]$ \\
\cmidrule(l){2-7}
 & \multirow{4}{*}{LMSYS-Chat-1M} & Qwen2.5-7B & $.1313\,[.0939,.1699]$ & $\mathbf{.1224\,[.0820,.1657]}$ & $.1507\,[.0942,.2132]$ & $.1466\,[.1009,.1975]$ \\
 &  & Qwen2.5-72B & $.0664\,[.0500,.0839]$ & $\mathbf{.0656\,[.0495,.0825]}$ & $.0829\,[.0611,.1071]$ & $.0871\,[.0650,.1102]$ \\
 &  & Llama-3-8B & $\mathbf{.0446\,[.0369,.0529]}$ & $.0458\,[.0369,.0562]$ & $.0466\,[.0373,.0572]$ & $.0577\,[.0493,.0683]$ \\
 &  & Llama-3-70B & $.0488\,[.0362,.0641]$ & $\mathbf{.0488\,[.0350,.0663]}$ & $.0536\,[.0286,.0808]$ & $.0568\,[.0392,.0779]$ \\
\cmidrule(l){2-7}
 & \multirow{4}{*}{Alpaca} & Qwen2.5-7B & $.0643\,[.0520,.0775]$ & $\mathbf{.0599\,[.0494,.0706]}$ & $.0745\,[.0578,.0910]$ & $.0795\,[.0652,.0948]$ \\
 &  & Qwen2.5-72B & $\mathbf{.0701\,[.0531,.0933]}$ & $.0712\,[.0535,.0951]$ & $.1083\,[.0758,.1463]$ & $.0861\,[.0652,.1155]$ \\
 &  & Llama-3-8B & $.0372\,[.0324,.0427]$ & $\mathbf{.0369\,[.0311,.0440]}$ & $.0387\,[.0326,.0457]$ & $.0499\,[.0431,.0586]$ \\
 &  & Llama-3-70B & $\mathbf{.0461\,[.0359,.0578]}$ & $.0498\,[.0367,.0636]$ & $.0538\,[.0393,.0680]$ & $.0490\,[.0388,.0597]$ \\
\bottomrule
\end{tabular}}
\end{table*}

\subsection{Forecast error across remaining and completed lengths}

\begin{figure*}[!t]
    \centering
    \includegraphics[width=.88\textwidth]{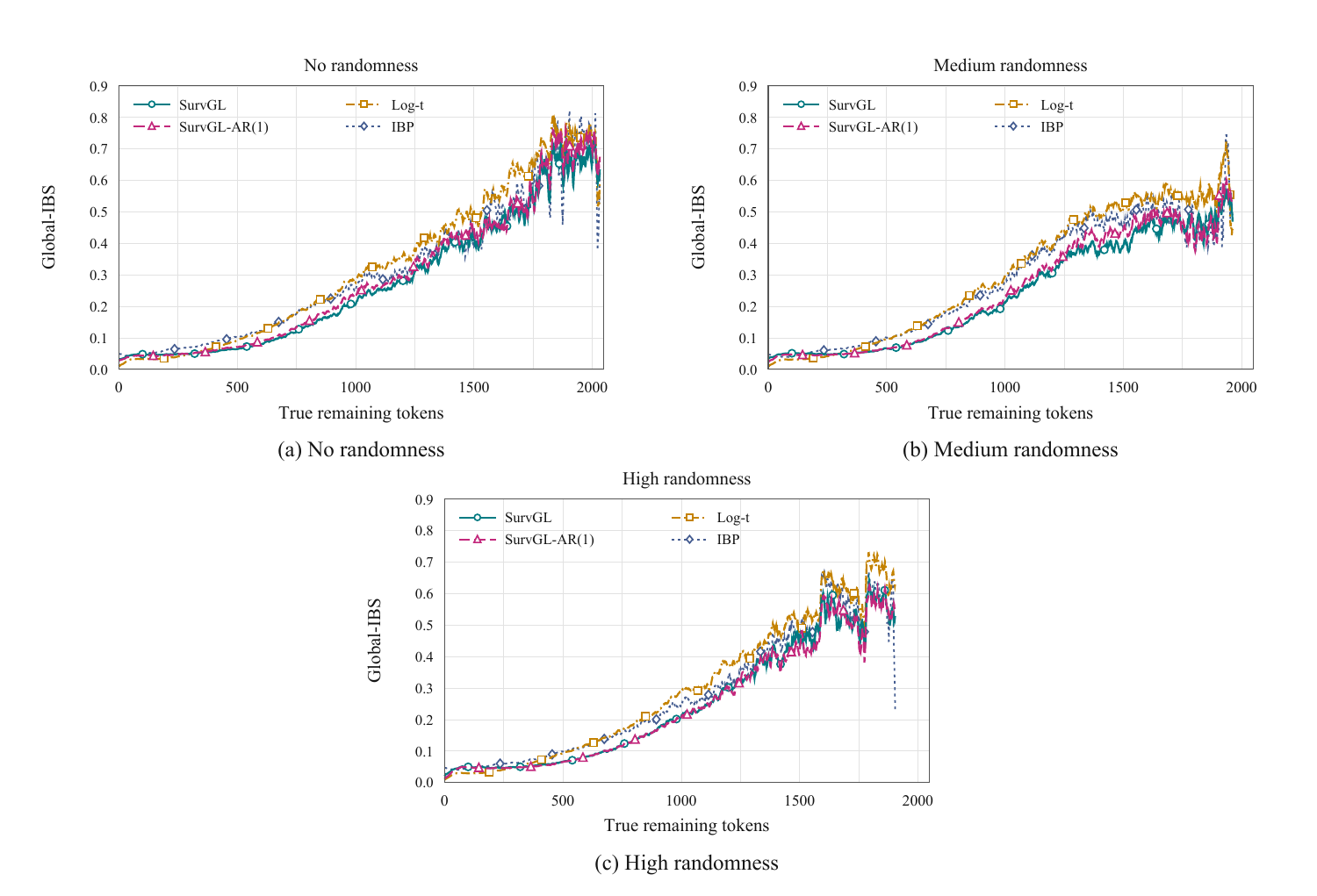}
    \caption{Forecast error by realized remaining token count for requests with observed EOS. Each curve shows $\mathrm{Global\text{-}IBS}$ across different values of the true remaining number of tokens.}
    \label{fig:ibs_vs_remaining}
\end{figure*}

\paragraph{Error by remaining length}
Figure~\ref{fig:ibs_vs_remaining} shows that, among requests with observed EOS, forecast error generally increases with the realized remaining generation length under all three decoding settings. Nevertheless, both \textit{SurvGL} variants achieve lower forecast errors than both baselines at around 512 remaining tokens in each setting. These results indicate that forecasting becomes more challenging when substantial decoding work remains, but that \textit{SurvGL} retains a comparative advantage at this relatively long remaining length.

\begin{figure*}[!t]
    \centering
    \includegraphics[width=.96\textwidth]{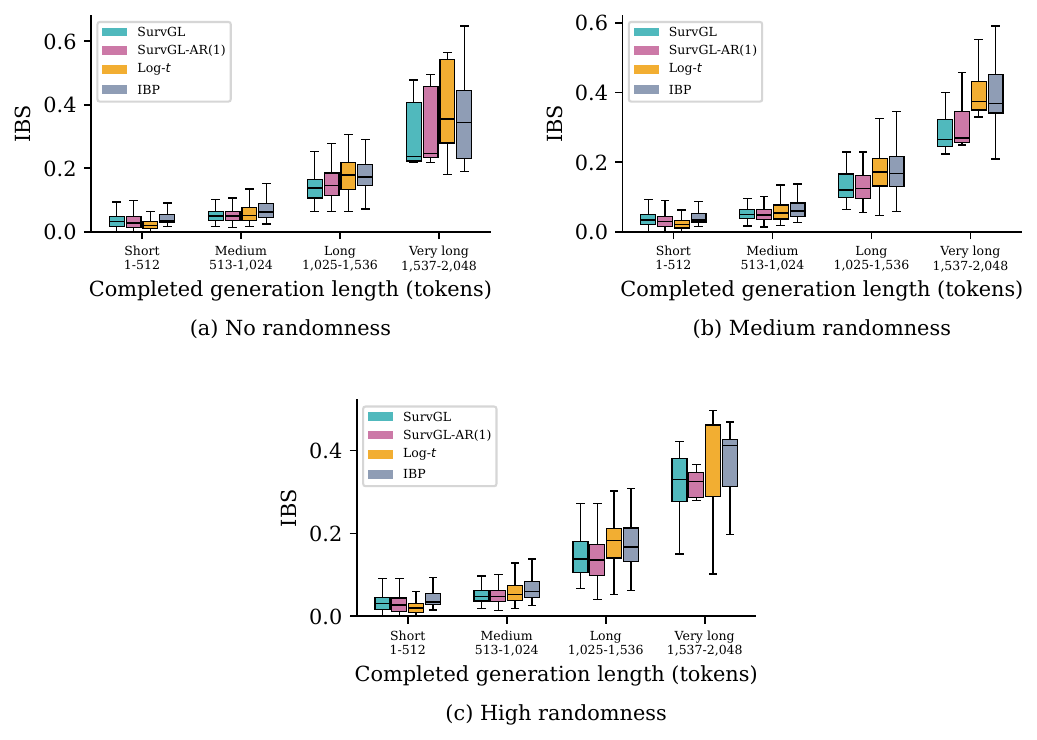}
    \caption{Distribution of the $IBS$ across different generation length groups for three decoding strategies.}
    \label{fig:length_group}
\end{figure*}

\paragraph{Error by completed response length}
Figure~\ref{fig:length_group} reveals a change in the relative performance of the predictors across response length groups. While Log-$t$ achieves the lowest median IBS in the shortest response group under all three decoding settings, both \textit{SurvGL} variants achieve lower median IBS than both baselines in each of the three longer groups across all settings. These results indicate that the predictive advantage of \textit{SurvGL} is more consistent for longer responses. This property is relevant to LLM serving, where long responses require more decoding iterations and accurate forecasts of their remaining lengths can inform scheduling and resource allocation.

\subsection{Calibration and interval coverage}
\label{sec:calibration}

As shown in Table~\ref{tab:calibration}, \textit{SurvGL} and \textit{SurvGL-AR(1)} achieve mean ECEs of 0.040 and 0.042 across the 36 configurations, respectively, compared with 0.069 for Log-$t$ and 0.055 for IBP. One of the two \textit{SurvGL} variants achieves the lowest ECE in 29 of the 36 configurations. These results indicate that both variants generally provide better-calibrated completion probabilities at the evaluated token budgets.

The mean empirical coverage of the central 90\% prediction intervals is 80.5\% for \textit{SurvGL} and 76.3\% for \textit{SurvGL-AR(1)}, compared with approximately 49.1\% for Log-$t$ and 47.4\% for IBP. In 33 of the 36 configurations, one of the two \textit{SurvGL} variants achieves the coverage closest to the nominal level. Thus, although both variants exhibit substantially better coverage than the baselines overall, their prediction intervals still tend to undercover, leaving room for further improvement in interval calibration.

{\setlength{\rightskip}{0pt plus 2em}
Temporal smoothing does not necessarily improve completion-probability calibration and interval coverage simultaneously. For example, on Llama-3-70B with ShareGPT52K at temperature \(0.4\), smoothing reduces the mean ECE across token budgets from 0.066 to 0.036, while empirical coverage decreases from 81.5\% to 73.8\%. This discrepancy indicates that calibration at selected token budgets and prediction interval coverage capture different aspects of forecast reliability and should be assessed separately.
\par}

\begin{table*}[!tbp]
\centering\footnotesize
\caption{Completion-probability calibration and central 90\% interval coverage on EOS-observed test trajectories. Each cell reports the mean of $\mathrm{ECE}_{10}(b)$ across the four token budgets followed by $\mathrm{Cov}_{90}$. Bold marks the lowest calibration error and the coverage closest to 0.90 within each configuration.}
\label{tab:calibration}
\setlength{\tabcolsep}{3.5pt}
\begin{tabular}{lllrrrr}
\toprule
Decoding & Dataset & LLM & SurvGL & SurvGL-AR(1) & Log-$t$ & IBP \\
\midrule
\multirow{12}{*}{Greedy} & \multirow{4}{*}{ShareGPT52K} & Qwen2.5-7B & 0.027 / 0.851 & \textbf{0.019} / \textbf{0.877} & 0.061 / 0.574 & 0.086 / 0.378 \\
 &  & Qwen2.5-72B & 0.034 / 0.862 & \textbf{0.031} / \textbf{0.863} & 0.082 / 0.291 & 0.056 / 0.378 \\
 &  & Llama-3-8B & \textbf{0.026} / \textbf{0.795} & 0.036 / 0.676 & 0.046 / 0.739 & 0.057 / 0.469 \\
 &  & Llama-3-70B & 0.048 / \textbf{0.869} & 0.047 / 0.854 & 0.044 / 0.562 & \textbf{0.033} / 0.499 \\
\cmidrule(l){2-7}
 & \multirow{4}{*}{LMSYS-Chat-1M} & Qwen2.5-7B & \textbf{0.044} / 0.785 & 0.049 / \textbf{0.817} & 0.068 / 0.461 & 0.077 / 0.418 \\
 &  & Qwen2.5-72B & \textbf{0.044} / \textbf{0.874} & 0.044 / 0.865 & 0.093 / 0.269 & 0.052 / 0.414 \\
 &  & Llama-3-8B & \textbf{0.026} / \textbf{0.786} & 0.030 / 0.738 & 0.047 / 0.625 & 0.049 / 0.531 \\
 &  & Llama-3-70B & 0.073 / 0.938 & 0.084 / \textbf{0.893} & \textbf{0.052} / 0.612 & 0.056 / 0.575 \\
\cmidrule(l){2-7}
 & \multirow{4}{*}{Alpaca} & Qwen2.5-7B & \textbf{0.047} / \textbf{0.763} & 0.057 / 0.730 & 0.074 / 0.592 & 0.062 / 0.475 \\
 &  & Qwen2.5-72B & \textbf{0.029} / \textbf{0.910} & 0.060 / 0.546 & 0.089 / 0.183 & 0.068 / 0.414 \\
 &  & Llama-3-8B & \textbf{0.033} / \textbf{0.716} & 0.042 / 0.612 & 0.060 / 0.528 & 0.044 / 0.552 \\
 &  & Llama-3-70B & 0.056 / 0.426 & 0.057 / 0.371 & 0.079 / 0.434 & \textbf{0.038} / \textbf{0.520} \\
\midrule
\multirow{12}{*}{Medium} & \multirow{4}{*}{ShareGPT52K} & Qwen2.5-7B & 0.032 / 0.887 & \textbf{0.024} / \textbf{0.907} & 0.065 / 0.535 & 0.075 / 0.395 \\
 &  & Qwen2.5-72B & \textbf{0.037} / \textbf{0.844} & 0.039 / 0.836 & 0.082 / 0.184 & 0.060 / 0.389 \\
 &  & Llama-3-8B & \textbf{0.039} / \textbf{0.815} & 0.053 / 0.659 & 0.050 / 0.703 & 0.064 / 0.444 \\
 &  & Llama-3-70B & 0.066 / \textbf{0.815} & 0.036 / 0.738 & 0.050 / 0.773 & \textbf{0.035} / 0.509 \\
\cmidrule(l){2-7}
 & \multirow{4}{*}{LMSYS-Chat-1M} & Qwen2.5-7B & \textbf{0.037} / 0.846 & 0.039 / \textbf{0.894} & 0.081 / 0.394 & 0.071 / 0.426 \\
 &  & Qwen2.5-72B & 0.053 / 0.912 & \textbf{0.050} / \textbf{0.904} & 0.106 / 0.392 & 0.051 / 0.425 \\
 &  & Llama-3-8B & \textbf{0.026} / \textbf{0.821} & 0.029 / 0.786 & 0.057 / 0.546 & 0.050 / 0.547 \\
 &  & Llama-3-70B & 0.048 / 0.913 & 0.048 / \textbf{0.902} & 0.059 / 0.434 & \textbf{0.043} / 0.579 \\
\cmidrule(l){2-7}
 & \multirow{4}{*}{Alpaca} & Qwen2.5-7B & \textbf{0.040} / \textbf{0.787} & 0.063 / 0.685 & 0.085 / 0.471 & 0.064 / 0.487 \\
 &  & Qwen2.5-72B & \textbf{0.027} / 0.848 & 0.037 / \textbf{0.911} & 0.092 / 0.190 & 0.066 / 0.432 \\
 &  & Llama-3-8B & \textbf{0.039} / \textbf{0.714} & 0.053 / 0.485 & 0.047 / 0.659 & 0.051 / 0.546 \\
 &  & Llama-3-70B & 0.045 / 0.499 & 0.041 / 0.576 & 0.076 / 0.233 & \textbf{0.031} / \textbf{0.577} \\
\midrule
\multirow{12}{*}{High} & \multirow{4}{*}{ShareGPT52K} & Qwen2.5-7B & 0.032 / \textbf{0.909} & \textbf{0.029} / 0.887 & 0.048 / 0.633 & 0.060 / 0.422 \\
 &  & Qwen2.5-72B & 0.038 / 0.855 & \textbf{0.038} / \textbf{0.867} & 0.083 / 0.187 & 0.058 / 0.380 \\
 &  & Llama-3-8B & 0.033 / \textbf{0.870} & \textbf{0.015} / 0.798 & 0.041 / 0.854 & 0.053 / 0.467 \\
 &  & Llama-3-70B & 0.045 / \textbf{0.870} & \textbf{0.032} / 0.864 & 0.048 / 0.608 & 0.041 / 0.472 \\
\cmidrule(l){2-7}
 & \multirow{4}{*}{LMSYS-Chat-1M} & Qwen2.5-7B & 0.061 / 0.772 & \textbf{0.033} / \textbf{0.900} & 0.088 / 0.566 & 0.076 / 0.432 \\
 &  & Qwen2.5-72B & \textbf{0.022} / \textbf{0.924} & 0.023 / 0.874 & 0.073 / 0.222 & 0.051 / 0.423 \\
 &  & Llama-3-8B & \textbf{0.024} / \textbf{0.797} & 0.054 / 0.489 & 0.052 / 0.578 & 0.055 / 0.521 \\
 &  & Llama-3-70B & 0.054 / 0.940 & \textbf{0.050} / \textbf{0.934} & 0.063 / 0.659 & 0.051 / 0.546 \\
\cmidrule(l){2-7}
 & \multirow{4}{*}{Alpaca} & Qwen2.5-7B & 0.045 / 0.729 & \textbf{0.043} / \textbf{0.879} & 0.084 / 0.441 & 0.062 / 0.467 \\
 &  & Qwen2.5-72B & 0.026 / \textbf{0.781} & \textbf{0.025} / 0.744 & 0.120 / 0.319 & 0.057 / 0.425 \\
 &  & Llama-3-8B & \textbf{0.025} / \textbf{0.800} & 0.029 / 0.731 & 0.042 / 0.783 & 0.040 / 0.566 \\
 &  & Llama-3-70B & 0.054 / 0.465 & 0.061 / 0.370 & 0.083 / 0.446 & \textbf{0.031} / \textbf{0.571} \\
\bottomrule
\end{tabular}\end{table*}

\subsection{Length uncertainty before the first output token}

At step zero, we compare the current-state \textit{SurvGL} head with Log-$t$ and IBP. Temporal smoothing begins at $k=1$, so this analysis focuses on the forecasts from heads that use the current state alone.
Table~\ref{tab:step0kl} evaluates the predictive distributions 
at step zero against the empirical generation length 
distributions obtained from repeated generations.

\textit{SurvGL} achieves the lowest KL divergence in 12 of 
the 24 stochastic decoding configurations, compared with 
seven for Log-$t$ and five for IBP. In particular, 
\textit{SurvGL} consistently outperforms both baselines on 
Qwen2.5-72B across all six dataset and sampling combinations, 
whereas Log-$t$ performs best on Llama-3-70B with ShareGPT52K 
under both sampling settings. These results demonstrate 
the ability of \textit{SurvGL} to characterize generation 
length uncertainty even before the first output token is 
generated. Although its relative performance varies across 
configurations, \textit{SurvGL} provides the most accurate 
distributional predictions among the evaluated methods 
in a larger number of configurations than either baseline.

\begin{table*}[!tbp]\centering\footnotesize
\caption{Step-zero KL divergence in nats by stochastic configuration, with 0.1\% uniform mixing. Bold marks the smallest divergence in each row, using unrounded scores.}
\label{tab:step0kl}
\begin{tabular}{lllrrrr}\toprule
Decoding & Dataset & LLM & Distinct lengths & SurvGL & Log-$t$ & IBP \\ \midrule
\multirow{12}{*}{Medium} & \multirow{4}{*}{ShareGPT52K} & Qwen2.5-7B & 87 & $2.5906$ & $3.0672$ & $\mathbf{2.4697}$ \\
 &  & Qwen2.5-72B & 59 & $\mathbf{3.1835}$ & $5.4123$ & $6.2687$ \\
 &  & Llama-3-8B & 93 & $\mathbf{1.8767}$ & $2.3259$ & $5.9728$ \\
 &  & Llama-3-70B & 43 & $2.8216$ & $\mathbf{1.8908}$ & $10.6914$ \\
\cmidrule(l){2-7}
 & \multirow{4}{*}{LMSYS-Chat-1M} & Qwen2.5-7B & 95 & $\mathbf{2.0637}$ & $2.1367$ & $5.5724$ \\
 &  & Qwen2.5-72B & 85 & $\mathbf{2.3275}$ & $3.5541$ & $7.5285$ \\
 &  & Llama-3-8B & 84 & $\mathbf{1.7210}$ & $2.9393$ & $3.5001$ \\
 &  & Llama-3-70B & 44 & $2.6392$ & $7.0073$ & $\mathbf{1.7543}$ \\
\cmidrule(l){2-7}
 & \multirow{4}{*}{Alpaca} & Qwen2.5-7B & 25 & $1.8925$ & $\mathbf{1.5682}$ & $2.3198$ \\
 &  & Qwen2.5-72B & 7 & $\mathbf{3.1671}$ & $7.2284$ & $3.8840$ \\
 &  & Llama-3-8B & 30 & $2.4450$ & $\mathbf{0.9978}$ & $2.1537$ \\
 &  & Llama-3-70B & 3 & $\mathbf{3.4890}$ & $7.9332$ & $4.2867$ \\
\midrule
\multirow{12}{*}{High} & \multirow{4}{*}{ShareGPT52K} & Qwen2.5-7B & 84 & $2.1150$ & $\mathbf{1.8621}$ & $2.6139$ \\
 &  & Qwen2.5-72B & 74 & $\mathbf{2.6301}$ & $4.8862$ & $5.7382$ \\
 &  & Llama-3-8B & 88 & $\mathbf{1.9214}$ & $2.9613$ & $6.9630$ \\
 &  & Llama-3-70B & 71 & $1.8369$ & $\mathbf{1.2225}$ & $1.8923$ \\
\cmidrule(l){2-7}
 & \multirow{4}{*}{LMSYS-Chat-1M} & Qwen2.5-7B & 93 & $\mathbf{2.0965}$ & $2.3800$ & $5.5123$ \\
 &  & Qwen2.5-72B & 80 & $\mathbf{2.4333}$ & $5.0157$ & $5.8090$ \\
 &  & Llama-3-8B & 85 & $1.6797$ & $\mathbf{1.5600}$ & $3.9847$ \\
 &  & Llama-3-70B & 69 & $3.0950$ & $2.8456$ & $\mathbf{2.6053}$ \\
\cmidrule(l){2-7}
 & \multirow{4}{*}{Alpaca} & Qwen2.5-7B & 31 & $1.5804$ & $\mathbf{1.2056}$ & $2.1126$ \\
 &  & Qwen2.5-72B & 10 & $\mathbf{2.8699}$ & $4.8867$ & $3.5629$ \\
 &  & Llama-3-8B & 31 & $3.7174$ & $4.4605$ & $\mathbf{2.1159}$ \\
 &  & Llama-3-70B & 5 & $4.0414$ & $5.0992$ & $\mathbf{3.9673}$ \\
\bottomrule\end{tabular}\end{table*}

\subsection{Prediction overhead}

As shown in Table~\ref{tab:overhead}, \textit{SurvGL} achieves the lowest mean prediction-head latency across all four LLMs. Both \textit{SurvGL} variants produce 128 forecasts in less than 0.5\,ms per batch and consistently exhibit lower latency than Log-$t$ and IBP.

Compared with \textit{SurvGL}, \textit{SurvGL-AR(1)} introduces an additional mean latency of approximately 0.02--0.05\,ms per batch and an additional attributed GPU memory cost of 4.75--16.00\,MiB across the four LLMs, without increasing the number of trainable parameters. These additional costs arise from maintaining and updating the smoothed hidden state for each active request.

Overall, both \textit{SurvGL} variants provide low-latency distributional forecasts at the prediction-head level, with temporal smoothing introducing only a small additional latency but requiring additional GPU memory. These results support the computational feasibility of online forecasting during LLM decoding.

\begin{table*}[!tp]
\centering
\footnotesize
\caption{Prediction-head latency per batch (mean $\pm$ 95\% confidence-interval half-width), attributed GPU memory, and trainable parameter count. Bold marks the lowest value in each column within each LLM.}
\label{tab:overhead}
\setlength{\tabcolsep}{3pt}
\renewcommand{\arraystretch}{0.91}
\begin{tabular}{llrrr}
\toprule
LLM & Method & Latency (ms) & Mem. (MiB) & Parameters \\
\midrule
\multirow{4}{*}{Qwen2.5-7B} & \textit{SurvGL} & $\boldsymbol{0.3007 \pm 0.0005}$ & 27.26 & 5,246,464 \\
& SurvGL-AR(1) & $0.3294 \pm 0.0006$ & 38.26 & 5,246,464 \\
& \textit{Log-$t$} & $14.9889 \pm 0.2966$ & 24.01 & 4,393,474 \\
& \textit{IBP} & $2.4706 \pm 0.0404$ & \textbf{22.03} & \textbf{2,562,315} \\
\midrule
\multirow{4}{*}{Qwen2.5-72B} & \textit{SurvGL} & $\boldsymbol{0.1866 \pm 0.0008}$ & \textbf{29.26} & 5,245,440 \\
& SurvGL-AR(1) & $0.2315 \pm 0.0335$ & 40.01 & 5,245,440 \\
& \textit{Log-$t$} & $13.3840 \pm 0.0480$ & 36.76 & \textbf{4,392,453} \\
& \textit{IBP} & $2.4948 \pm 0.0384$ & 51.28 & 9,182,218 \\
\midrule
\multirow{4}{*}{Llama-3-8B} & \textit{SurvGL} & $\boldsymbol{0.1695 \pm 0.0005}$ & 17.26 & 3,148,288 \\
& SurvGL-AR(1) & $0.1925 \pm 0.0006$ & 22.01 & 3,148,288 \\
& \textit{Log-$t$} & $14.9075 \pm 0.1078$ & \textbf{12.01} & \textbf{2,295,298} \\
& \textit{IBP} & $2.5108 \pm 0.0362$ & 32.03 & 2,889,995 \\
\midrule
\multirow{4}{*}{Llama-3-70B} & \textit{SurvGL} & $\boldsymbol{0.3810 \pm 0.0010}$ & 52.01 & 6,294,273 \\
& SurvGL-AR(1) & $0.4016 \pm 0.0011$ & 68.01 & 6,294,273 \\
& \textit{Log-$t$} & $14.3913 \pm 0.0756$ & \textbf{22.01} & \textbf{4,392,450} \\
& \textit{IBP} & $1.6454 \pm 0.0124$ & 22.52 & 4,462,602 \\
\bottomrule
\end{tabular}
\end{table*}

\section{Discussion}
\subsection{Implications for LLM scheduling}

Compared with point estimates of remaining generation length, 
the full predictive distribution provided by \textit{SurvGL} 
offers richer information for scheduling decisions. For example, 
two requests with the same expected remaining length may have 
substantially different probabilities of completing within a 
given number of decoding steps. Such differences can be exploited 
by distribution-aware scheduling policies, such as Gittins-index 
policies, to make more informed scheduling decisions. Moreover, 
\textit{SurvGL} dynamically updates the predicted distribution 
as generation progresses, enabling scheduling policies to adapt 
to newly available information during decoding. These properties 
make \textit{SurvGL} applicable to a range of scheduling policies 
that leverage distributional information. The practical benefits 
of integrating \textit{SurvGL} into LLM serving systems remain 
to be investigated through end-to-end evaluation.

\subsection{Limitations and future work}

Although \textit{SurvGL} is evaluated across multiple LLMs, 
datasets, and decoding settings, its generalizability to unseen 
models, workloads, and decoding configurations remains to be 
established. Future work could investigate how to improve 
cross-model and cross-domain generalization, reducing the need 
for predictor retraining. Furthermore, while 
\textit{SurvGL} captures the uncertainty inherent in remaining 
generation length, it does not explicitly quantify the 
uncertainty in the predicted distribution itself. Incorporating 
such uncertainty estimates could improve the reliability of 
downstream scheduling decisions. Finally, integrating 
\textit{SurvGL} into practical LLM serving systems requires 
careful consideration of the computational and memory overhead 
introduced by online prediction. Future end-to-end evaluations 
should assess the trade-offs between prediction overhead and 
scheduling benefits in terms of request latency, system 
throughput, and service-level objective attainment.

\section{Conclusion}
\textit{SurvGL} uses validation-selected decoder representations and a lightweight MLP to forecast the distribution of remaining generation length at each decoding step. \textit{SurvGL-AR(1)} smooths the selected decoder states over time. Experimental results show that both \textit{SurvGL} variants have lower Global-IBS point estimates than both baselines in most configurations, while maintaining low prediction-head latency. These findings demonstrate the effectiveness of \textit{SurvGL} in providing 
accurate and computationally efficient distributional predictions of remaining generation length, highlighting its potential to enable uncertainty-aware scheduling and improve the efficiency of LLM serving systems.

\raggedbottom
\setlength{\bibsep}{1pt}
\clearpage
\AtBeginEnvironment{thebibliography}{%
  \raggedright
  \urlstyle{same}
  \Urlmuskip=0mu plus 1mu\relax
}
\bibliographystyle{survgl-num}
\bibliography{references}

@inproceedings{shahout2024dont,
  title     = {Don't Stop Me Now: Embedding Based Scheduling
               for {LLM}s},
  author    = {Shahout, Rana and Malach, Eran and Liu, Chunwei
               and Jiang, Weifan and Yu, Minlan
               and Mitzenmacher, Michael},
  booktitle = {International Conference on Learning Representations},
  year      = {2025}
,
  url = {https://proceedings.iclr.cc/paper_files/paper/2025/hash/9eb8b5ccb0de594a16548f7c058fdadf-Abstract-Conference.html}
}

@inproceedings{zheng2023response,
  author    = {Zheng, Zangwei and Ren, Xiaozhe and Xue, Fuzhao and
               Luo, Yang and Jiang, Xin and You, Yang},
  title     = {Response Length Perception and Sequence Scheduling:
               {A}n {LLM}-Empowered {LLM} Inference Pipeline},
  booktitle = {Advances in Neural Information Processing Systems},
  volume    = {36},
  publisher = {Curran Associates},
  year      = {2023}
,
  doi = {10.52202/075280-2859}
}

@inproceedings{prompt2length,
  author       = {Niu, Haoyi and Lin, Lu and Zhao, Weichi and Gao, Feng and Gao, Xiang},
  title        = {{Prompt2Length}: A Lightweight Model for Predicting Output
                  Length in {LLM} Inference},
  booktitle    = {International Conference on Artificial Intelligence,
                  Automation and High Performance Computing (AIAHPC)},
  publisher    = {IEEE},
  year         = {2025}
,
  doi = {10.1109/AIAHPC66801.2025.11290434}
}

@misc{chen2025robust,
  author       = {Chen, Zixi and Ye, Yinyu and Zhou, Zijie},
  title        = {Adaptively Robust {LLM} Inference Optimization under
                  Prediction Uncertainty},
  year         = {2025},
  howpublished = {arXiv preprint arXiv:2508.14544}
,
  url = {https://arxiv.org/abs/2508.14544},
  doi = {10.48550/arXiv.2508.14544}
}

@inproceedings{jin2023s3,
  title     = {{$S^3$: Increasing GPU utilization during generative
               inference for higher throughput}},
  author    = {Jin, Yunho and Wu, Chun-Feng and Brooks, David
               and Wei, Gu-Yeon},
  booktitle = {Advances in Neural Information Processing Systems},
  volume    = {36},
  year      = {2023}
,
  doi = {10.52202/075280-0791}
}

@inproceedings{piotrowski2025graph,
    title     = {When Will the Tokens End? Graph-Based Forecasting
               for {LLM}s Output Length},
  author    = {Piotrowski, Grzegorz and Bystro{\'n}ski, Mateusz
               and Ho{\l}ysz, Miko{\l}aj and Binkowski, Jakub
               and Chodak, Grzegorz and Kajdanowicz, Tomasz Jan},
  booktitle = {Proceedings of the 63rd Annual Meeting of the
               Association for Computational Linguistics
               (Volume 4: Student Research Workshop)},
  editor    = {Zhao, Jin and Wang, Mingyang and Liu, Zhu},
  pages     = {843--848},
  address   = {Vienna, Austria},
  publisher = {Association for Computational Linguistics},
  month     = jul,
  year      = {2025}
,
  doi = {10.18653/v1/2025.acl-srw.61}
}

@inproceedings{qiu2024proxy,
  author       = {Qiu, Haoran and Mao, Weichao and Patke, Archit and
                  Cui, Shengkun and Jha, Saurabh and Wang, Chen and
                  Franke, Hubertus and Kalbarczyk, Zbigniew T. and
                  Ba{\c{s}}ar, Tamer and Iyer, Ravishankar K.},
  title        = {Efficient Interactive {LLM} Serving with Proxy Model-based
                  Sequence Length Prediction},
  year         = {2024},
  booktitle = {5th International Workshop on Cloud Intelligence / AIOps at ASPLOS 2024}
,
  url = {https://arxiv.org/abs/2404.08509},
  note = {Open manuscript DOI \href{https://doi.org/10.48550/arXiv.2404.08509}{10.48550/arXiv.2404.08509}}
}

@inproceedings{zheng2026uncertainty,
  author       = {Zheng, Haoyu and Zhang, Yongqiang and Fu, Fangcheng and
                  Zhou, Xiaokai and Luo, Hao and Zhu, Hongchao and
                  Zhu, Yuanyuan and Wang, Hao and Yan, Xiao and Jiang, Jiawei},
  title        = {Scheduling {LLM} Inference with Uncertainty-Aware Output
                  Length Predictions},
  year         = {2026},
  booktitle = {Proceedings of the 43rd International Conference on Machine Learning},
  series = {Proceedings of Machine Learning Research},
  volume = {306},
  pages = {163894--163918},
  publisher = {PMLR}
,
  url = {https://proceedings.mlr.press/v306/zheng26ae.html}
}

@misc{llama3modelcard,
  author       = {{AI@Meta}},
  title        = {Llama 3 Model Card},
  year         = {2024},
  url = {https://github.com/meta-llama/llama-models/blob/main/models/llama3/MODEL_CARD.md},
  lastchecked = {10 December 2026}
}

@misc{qwen2.5,
  author       = {{Qwen Team}},
  title        = {Qwen2.5: A Party of Foundation Models},
  year         = {2024},
  url = {https://qwenlm.github.io/blog/qwen2.5/},
  lastchecked = {10 December 2026}
}

@misc{alpaca,
  author       = {Taori, Rohan and Gulrajani, Ishaan and Zhang, Tianyi and
                  Dubois, Yann and Li, Xuechen and Guestrin, Carlos and
                  Liang, Percy and Hashimoto, Tatsunori B.},
  title        = {Stanford Alpaca: An Instruction-following {LLaMA} Model},
  year         = {2023},
  url = {https://github.com/tatsu-lab/stanford_alpaca},
  lastchecked = {10 December 2026}
}

@inproceedings{zheng2023lmsyschat1m,
  author       = {Zheng, Lianmin and Chiang, Wei-Lin and Sheng, Ying and
                  Li, Tianle and Zhuang, Siyuan and Wu, Zhanghao and
                  Zhuang, Yonghao and Li, Zhuohan and Lin, Zi and
                  Xing, Eric P. and Gonzalez, Joseph E. and
                  Stoica, Ion and Zhang, Hao},
  title        = {{LMSYS}-Chat-1M: A Large-Scale Real-World {LLM}
                  Conversation Dataset},
  year         = {2024},
  booktitle = {International Conference on Learning Representations}
,
  url = {https://proceedings.iclr.cc/paper_files/paper/2024/hash/5f9bfdfe3685e4ccdbc0e7fb29cccf2a-Abstract-Conference.html}
}

@misc{ryoko2023sharegpt52k,
  author = {{RyokoAI}},
  title = {{ShareGPT52K} Dataset},
  year = {2023},
  url = {https://huggingface.co/datasets/RyokoAI/ShareGPT52K},
  lastchecked = {10 December 2026}
}

@article{brier1950verification,
  author  = {Brier, Glenn W.},
  title   = {Verification of Forecasts Expressed in Terms of Probability},
  journal = {Monthly Weather Review},
  volume  = {78},
  number  = {1},
  pages   = {1--3},
  year    = {1950}
,
  doi = {10.1175/1520-0493(1950)078<0001:VOFEIT>2.0.CO;2}
}

@inproceedings{lee2018deephit,
  author    = {Lee, Changhee and Zame, William R. and Yoon, Jinsung and
               van der Schaar, Mihaela},
  title     = {{DeepHit}: A Deep Learning Approach to Survival Analysis
               with Competing Risks},
  booktitle = {Proceedings of the AAAI Conference on Artificial Intelligence},
  volume    = {32},
  publisher = {AAAI Press},
  year      = {2018}
,
  pages = {2314--2321},
  doi = {10.1609/aaai.v32i1.11842}
}

@article{graf1999assessment,
  author  = {Graf, Erika and Schmoor, Claudia and Sauerbrei, Willi and
             Schumacher, Martin},
  title   = {Assessment and Comparison of Prognostic Classification Schemes
             for Survival Data},
  journal = {Statistics in Medicine},
  volume  = {18},
  number  = {17--18},
  pages   = {2529--2545},
  year    = {1999}
,
  doi = {10.1002/(SICI)1097-0258(19990915/30)18:17/18<2529::AID-SIM274>3.0.CO;2-5}
}

@inproceedings{garrido2023rankme,
  author = {Garrido, Quentin and Balestriero, Randall and Najman, Laurent and LeCun, Yann},
  title = {{RankMe}: Assessing the Downstream Performance of Pretrained Self-Supervised Representations by Their Rank},
  booktitle = {Proceedings of the 40th International Conference on Machine Learning},
  series = {Proceedings of Machine Learning Research},
  volume = {202},
  pages = {10929--10974},
  publisher = {PMLR},
  year = {2023},
  url = {https://proceedings.mlr.press/v202/garrido23a.html}
}

@inproceedings{roy2007effective,
  author={Roy, Olivier and Vetterli, Martin}, title={The Effective Rank: A Measure of Effective Dimensionality},
  booktitle={European Signal Processing Conference}, year={2007},
  pages = {606--610},
  url = {https://eurasip.org/Proceedings/Eusipco/Eusipco2007/Papers/a5p-h05.pdf}
}

@inproceedings{kornblith2019similarity,
    title={Similarity of Neural Network Representations Revisited},
    author={Kornblith, Simon and Norouzi, Mohammad and Lee, Honglak and Hinton, Geoffrey},
    booktitle={Proceedings of the 36th International Conference on Machine Learning (ICML)},
    volume={97}, pages={3519--3529}, year={2019}, publisher={PMLR}, series={Proceedings of Machine Learning Research},
  url = {https://proceedings.mlr.press/v97/kornblith19a.html}
}

@misc{gwak2025layer,
    title={Layer-aware Embedding Fusion for {LLM}s in Text Classifications},
    author={Gwak, Jiho and Jung, Yuchul},
    howpublished={arXiv preprint arXiv:2504.05764}, year={2025},
  url = {https://arxiv.org/abs/2504.05764},
  doi = {10.48550/arXiv.2504.05764}
}

@inproceedings{peters2018deep,
    title={Deep Contextualized Word Representations},
    author={Peters, Matthew E. and Neumann, Mark and Iyyer, Mohit and Gardner, Matt and Clark, Christopher and Lee, Kenton and Zettlemoyer, Luke},
    booktitle={Proceedings of the 2018 Conference of the North American Chapter of the Association for Computational Linguistics: Human Language Technologies (NAACL-HLT)},
    pages={2227--2237}, year={2018},
  doi = {10.18653/v1/N18-1202}
}

@misc{gan2026sagesched,
 author={Gan, Zhenghao and Bao, Yichen and Liu, Yifei and Chen, Chen and Chen, Quan and Guo, Minyi},
 title={{SageSched}: Efficient {LLM} Scheduling Confronting Demand Uncertainty and Hybridity},
 year={2026}, howpublished={arXiv preprint arXiv:2603.07917},
  url = {https://arxiv.org/abs/2603.07917},
  doi = {10.48550/arXiv.2603.07917}
}

@inproceedings{wen2026outlets,
  author    = {Wen, Weihuang and Liu, Yingying and Liu, Yichuan and Zeng, Wenqi and Zhou, Li and Sun, Chumin and Sun, Jie and Yu, Tianshu},
  title     = {{OUTLETS}: Output-Length Prediction from Speculative Decoding Backbones},
  booktitle = {Proceedings of the 2026 Conference on Empirical Methods in Natural Language Processing},
  publisher = {Association for Computational Linguistics},
  pages     = {8385--8401},
  year      = {2026},
  doi       = {10.18653/2026.emnlp-main.366}
}

@inproceedings{tenney2019bert,
  author    = {Tenney, Ian and Das, Dipanjan and Pavlick, Ellie},
  title     = {{BERT} Rediscovers the Classical {NLP} Pipeline},
  booktitle = {Proceedings of the 57th Annual Meeting of the Association for Computational Linguistics},
  publisher = {Association for Computational Linguistics},
  pages     = {4593--4601},
  year      = {2019},
  doi       = {10.18653/v1/P19-1452}
}

@inproceedings{merzouk2026remaining,
  author    = {Merzouk, Mohamed Amine and Carpov, Dmitri and Bronzi, Mirko
               and Fornasiere, Damiano and Oberman, Adam},
  title     = {How Much is Left? {LLM}s Linearly Encode Their Remaining Output Length},
  booktitle = {Advances in Neural Information Processing Systems},
  volume    = {39},
  year      = {2026},
  url       = {https://openreview.net/forum?id=vPQUUDiAuf},
  note      = {To appear. Camera-ready version at
               \href{https://arxiv.org/abs/2607.05316v2}{arXiv:2607.05316v2}}
}

@book{brown1975statistical,
  author    = {Brown, B. W.},
  title     = {Statistical Models and Methods for Lifetime Data},
  publisher = {Wiley},
  year      = {1975}
}

@article{kvamme2019time,
  author  = {Kvamme, H{\aa}vard and Borgan, {\O}rnulf and Scheel, Ida},
  title   = {Time-to-Event Prediction with Neural Networks and {Cox} Regression},
  journal = {Journal of Machine Learning Research},
  volume  = {20},
  number  = {129},
  pages   = {1--30},
  year    = {2019}
}

@article{muller2025optimizing,
  author  = {M{\"u}ller, Alexander},
  title   = {Optimizing Large Language Model Inference: Strategies for
             Latency Reduction, Energy Efficiency, and Cybersecurity
             Applications},
  journal = {Academic Research Library for International Journal of
             Computer Science \& Information System},
  volume  = {10},
  number  = {11},
  pages   = {93--97},
  year    = {2025}
}

@inproceedings{vaswani2017attention,
  author    = {Vaswani, Ashish and Shazeer, Noam and Parmar, Niki and
               Uszkoreit, Jakob and Jones, Llion and Gomez, Aidan N. and
               Kaiser, {\L}ukasz and Polosukhin, Illia},
  title     = {Attention Is All You Need},
  booktitle = {Advances in Neural Information Processing Systems (NIPS)},
  volume    = {30},
  pages     = {5998--6008},
  publisher = {Curran Associates},
  year      = {2017}
}

@misc{deng2026survgl,
  author       = {Deng, Gansen and Deng, Lianbing},
  title        = {{SurvGL}: Survival-based Generation Length Distribution Modeling for {LLMs}},
  year         = {2026},
  howpublished = {Accepted for publication at the 4th CAAI International Conference on Artificial Intelligence (CICAI 2026)}
}
\end{document}